\documentclass[12pt]{article}

\usepackage{amsfonts}
\usepackage{amsmath,amssymb,mathtools}
\usepackage[utf8]{inputenc}
\usepackage[T1]{fontenc}
\usepackage[english]{babel}
\usepackage[left=2cm,right=1.5cm,top=1.5cm,bottom=1.5cm,bindingoffset=0cm]{geometry}

\newtheorem{remark}{Remark}
\numberwithin{equation}{section}
\usepackage[hidelinks]{hyperref}
\newtheorem{theorem}{Theorem}
\begin{document}
	
	\title{Gradient-Holonomic Analysis of the Mikhailov–Novikov–Wang Dynamical System: 
		Conservation Laws, Poisson Structures and Lax Representation}
	\author{\textbf{Yarema A. Prykarpatskyy} \\
		Department of Applied Mathematics, University of Agriculture in Kraków, \\
		Aleja Mickiewicza 21, Kraków, 31-120, Poland  \\
		Institute of Mathematics of NAS of Ukraine, 3 Tereschenkivska st.,\\ Kyiv-4, 01024, Ukraine\\
		\and
		\textbf{Mykola Prytula}\\
		Department of Discrete Analysis and Intelligent System, \\I.~Franko National University of Lviv, Universytetska Str., 1, 79602, Lviv, Ukraine}
	\date{}
	\maketitle
	
	\begin{abstract}
		We investigate the Mikhailov--Novikov--Wang nonlinear dynamical system on a periodic functional manifold. The gradient-holonomic approach is applied to the construction of conservation laws from the formal asymptotic solutions of the adjoint linearized equation. The small-parameter method yields a pair of implectic operators and an associated formal recursion operator. Using the spectral relation for the Poisson pencil and the Novikov--Marchenko equation for the monodromy matrix, we construct Lax matrix representation. The point transformation $z=w-u^2$ identifies the resulting flow and spatial spectral problem with those of the Ito system. The results provide a constructive account of the Hamiltonian and spectral structures of the reduced system.
	\end{abstract}
	\noindent\textbf{Keywords:} Mikhailov--Novikov--Wang system; gradient-holonomic algorithm; conservation laws; Poisson pencil; recursion operator; Lax pair.
	
	\section{Introduction}
	
	The classification of integrable nonlinear evolution equations and the construction of their Hamiltonian and spectral representations are central problems in the theory of integrable systems. Mikhailov, Novikov and Wang used the perturbative symmetry approach to classify integrable nonevolutionary equations and to construct associated Hamiltonian and recursion operators \cite{Mikhailov2007}. It is important to distinguish the sixth-order nonevolutionary equation considered here from the fifth-order two-component evolutionary system also known as the Mikhailov--Novikov--Wang (MNW) system. The $3\times3$ matrix spectral problem and the corresponding Hamiltonian hierarchy studied by Shan and Zhu \cite{Shan2012} pertain to the latter system, which admits a reduction to the Kaup--Kupershmidt equation.
	
	Several authors have investigated explicit solutions of the MNW equation, including kink-type multisoliton solutions obtained by a simplified Hirota method \cite{Ray2021}, and solutions obtained by other analytical techniques \cite{Akbulut2023,Kumar2023,Demiray2023,Younas2025}. Analytical and numerical studies are reported in \cite{Han2023,Khater2024}, and stability calculations in \cite{Hossain2024}. A higher-dimensional extension was studied in \cite{Wazwaz2022}. The present work instead focuses on the constructive Hamiltonian and spectral analysis of the two-component evolutionary system.
	
	Our aim is to apply the gradient-holonomic algorithm \cite{PrMyk,HePrytPr,BlackPrykSam} directly to the two-component evolutionary formulation of the sixth-order nonevolutionary equation in \cite{Mikhailov2007}. In particular, we seek to derive conserved densities, recover the implectic operators and construct a Lax representation from their spectral relation.
	
	We consider the family of systems introduced in \cite{Mikhailov2007} 
	\begin{equation}  \label{eqno01}
		\left\{ 
		\begin{array}{l}
			u_t = v_x \\ 
			v_t= v_{xxx} + D_x[ c_1 uu_{xx} + c_2 u_x^2 + c_5 u^3] + c_3 uv_x + c_4 vu_x.%
		\end{array}
		\right.
	\end{equation}
	We restrict attention to the parameter relations $c_1=2c_2$, $c_3=-8c_2$, $c_4=-4c_2$
	and $c_5=-8c_2^2$. For simplicity we will use the specific case when $c_1=-2$%
	, $c_2=-1$, $c_3=8$, $c_4=4$, $c_5=-8$.
	
	Introducing the shift $v=w+u_{xx}+2u^2$ the system (\ref{eqno01}) can be
	rewritten in the following form: 
	\begin{eqnarray}  \label{eqno02}
		K[u,w]= 
		\begin{cases}
			u_t=u_{xxx}+4uu_x+w_x, \\ 
			w_t=2uu_{xxx}+4(uw)_x.%
		\end{cases}%
	\end{eqnarray}
	
	The normalized equation can also be obtained from the potential equation 
	\begin{eqnarray}  \label{eqno03}
		&&-m_{xxxt}-8m_xm_{xt}-4m_tm_{xx}+m_{tt}+2m_xm_{xxxx}+ \\
		&&+24m_x^2m_{xx}+4m_{xx}m_{xxx}=0,  \notag
	\end{eqnarray}
	where 
	\begin{eqnarray}  \label{eqno03_1}
		&&m_t-m_{xxx}-2m_x^2=v_x, \\
		&&4m_xm_t-2m_xm_{xxx}-m_{xx}^2-8m_x^3=v_t,
	\end{eqnarray}
	and $m=m(x,t)$. Using the condition $v_{xt}=v_{tx}$ and using the
	substitution $m_x=u$, $v_x=w$ in (\ref{eqno03_1}), we obtain the nonlinear
	dynamical system (\ref{eqno02}).
	
	The two-component system (\ref{eqno02}) is the subject of our investigation. An important observation is that the invertible point transformation
	\begin{equation}\label{eq:ito-transform}
		z=w-u^2
	\end{equation}
	brings it to the Ito system
	\begin{equation}\label{eq:ito-system}
		u_t=u_{xxx}+6uu_x+z_x,\qquad z_t=4u_xz+2uz_x.
	\end{equation}
	Indeed, substituting $w=z+u^2$ into the first equation of \eqref{eqno02} and using $z_t=w_t-2uu_t$ in the second equation gives \eqref{eq:ito-system}. This is precisely the quadratic-variable formulation of the Ito system studied in \cite{BlackPrykSam}.
	
	It is worth noting that an equivalent evolutionary system was already obtained by Mikhailov, Novikov and Wang in their classification of integrable nonevolutionary equations \cite{Mikhailov2007}. More precisely, introducing the differential substitution $V=Z+U_{xx}-3U^2$, they arrived at the system 
	\cite{Mikhailov2007}
	\[
	\begin{aligned}
	U_t&=U_{xxx}-6UU_x+Z_x,\\
	Z_t&=-2UZ_x-4U_xZ.
	\end{aligned}
	\]
	The change of signs $U=-u$, $Z=-z$ brings this system to \eqref{eq:ito-system}. Although the authors noted in a footnote that the system had previously been investigated by A.~B.~Shabat, who had also found a Lax representation, they did not explicitly identify it as the Ito system. Thus the equivalence is already implicit in \cite{Mikhailov2007}, whereas the direct point transformation \eqref{eq:ito-transform} makes the connection transparent in the $(u,w)$ variables adopted in the present work. In the literature considered here, we have not found this identification explicitly stated in these variables.
	
	The principal contribution of the present paper is methodological. Rather than transferring the known Hamiltonian and spectral structures of the Ito system by means of \eqref{eq:ito-transform}, we reconstruct these structures directly for the system \eqref{eqno02}. First, the formal asymptotic solution of the adjoint linearized equation yields recurrence relations for the conserved densities. Second, the small-parameter method applied to the Noether invariance equations provides the implectic operators and an associated formal recursion operator. Third, the spectral relation for the Poisson pencil, together with the Novikov--Marchenko equation for the monodromy matrix, leads to an explicit construction of a traceless $2\times2$ spatial Lax matrix through matrix equations in $\mathfrak{sl}(2;\mathbb{C})$. An independent scalar spectral argument provides the temporal Lax matrix and verifies the zero-curvature representation, while the Riccati expansion relates the spectral conservation laws to those obtained by the asymptotic method.
	
	The explicit identification with the Ito system places these calculations in the context of the known Ito hierarchy and provides a basis for comparing the respective Hamiltonian and spectral structures. We performed the direct, unified gradient-holonomic construction in the original $(u,w)$ variables and made this connection explicit.
	
	\section{Conservation laws}
	
	Let us consider a nonlinear dynamical system (\ref{eqno02}) given on the
	infinite-dimensional smooth $2\pi $-periodic manifold $M\subset C^{\infty }(%
	\mathbb{R}/2\pi \mathbb{Z};\mathbb{R}^{2})$, where $t\in \mathbb{R}$ is the
	evolution parameter, and $K:M\rightarrow T(M)$ is a Fr\'{e}chet-smooth
	polynomial vector field. 
	Using the methods developed in \cite{PrMyk,HePrytPr}, we will show that for
	the dynamical system (\ref{eqno02}) on the functional manifold $M$, there
	exists a Lax-type representation and a formal Hamiltonian hierarchy. We first construct its conserved densities. 
	To this end, we describe the asymptotic solutions of the linear Noether-Lax
	equation 
	\begin{equation}
		\varphi _{t}+K^{\prime ,\ast }\varphi =0,  \label{eqno04}
	\end{equation}%
	where $\varphi \in T^{\ast }(M)$, the prime denotes the Fr\'{e}chet
	derivative of the nonlinear local functional $K:M\rightarrow T(M)$, and "$%
	\ast $" denotes the conjugation with respect to the standard bilinear form
	on $T^{\ast }(M)\times T{(M)}$. The operator $K^{\prime \ast }:T^{\ast
	}(M)\rightarrow T^{\ast }(M)$ is differential and, according to (\ref{eqno02}%
	), has the form 
	\begin{equation}\label{eqno05}
		K^{\prime ,\ast }=\left( 
		\begin{array}{lll}
			-4u\partial -\partial ^{3} &  & 2u_{xxx}-2\partial ^{3}u-4w\partial  \\ 
			& \  &  \\ 
			-\partial  & \  & -4u\partial 
		\end{array}%
		\right) .
	\end{equation}%
	This means that the linear differential equation (\ref{eqno04}) can admit an
	asymptotic solution $\varphi \in T^{\ast }(M)$ in the form 
	\begin{equation}
		\varphi \left( x,t;\lambda \right) =\left( 
		\begin{array}{l}
			1 \\ 
			b\left( x,t;\lambda \right) 
		\end{array}%
		\right) \exp \left[ \lambda x+\lambda ^{3}{t}+\partial ^{-1}\sigma \left(
		x;\lambda \right) \right] ,  \label{eqno06}
	\end{equation}%
	where $\lambda \in \mathbb{C}$ is a complex parameter, and the operation of
	(indefinite) integration in the case of the periodic manifold $M$ is defined
	as 
	\begin{equation}
		\partial ^{-1}(\cdot )dx=(1/2)[\int_{x_{0}}^{x}(\cdot
		)dx-\int_{x}^{x_{0}+2\pi }(\cdot )dx],  \label{eqno07}
	\end{equation}%
	where $x_{0}$ is an arbitrary marked point. Obviously, the operation (\ref%
	{eqno07}) has the necessary property $\partial \cdot \partial
	^{-1}=1,~~\partial =\partial /\partial x$ and 
	\begin{eqnarray}
		&&\sigma \left( x,t;\lambda \right) \simeq \sum\limits_{j=-1}^{\infty
		}\sigma _{j}\left[ u\right] \lambda ^{-j}=\lambda \sigma _{-1}+\sigma
		_{0}+\lambda ^{-1}\sigma _{1}+....,  \notag \\
		&&b\left( x,t;\lambda \right) \simeq \sum\limits_{{j=0}}^{\infty }b_{j}\left[
		u\right] \lambda ^{-j}=b_{0}+\lambda ^{-1}b_{1}+....  \label{eqno08}
	\end{eqnarray}%
	are the corresponding asymptotic expansions as $|\lambda |\rightarrow \infty$.
Substituting (\ref{eqno08}) into (\ref{eqno06}), from (\ref{eqno04}) we find
an infinite system of recurrence relations 
\begin{eqnarray}  \label{eqno09}
	&& -4u\delta_{j,-1}+ \partial^{-1} \sigma_{j,t}-4u \sigma_{j}-3 \sigma_{j+2}
	-3 \sigma_{j+1,x}- \sigma_{j,xx}-4wb_{j,x}-4w b_{j+1}-  \notag \\
	&&
	-6u_{xx}b_{j,x}-6u_{xx}b_{j+1}-6u_xb_{j,xx}-12u_xb_{j+1,x}-6u_xb_{j+2}-2ub_{j,xxx}-6ub_{j+1,xx}-
	\notag \\
	&& -6ub_{j+2,x}-2ub_{j+3} -3\sum\limits_{k=0}^{\infty} \sigma_{j+1-k}
	\sigma_k-3 \sum\limits_{k=0}^{\infty} \sigma_{j-k}
	\sigma_{k,x}-4w\sum\limits_{k=0}^{\infty} b_{j-k} \sigma_k-  \notag \\
	&& -6u_{xx} \sum\limits_{k=0}^{\infty} b_{j-k}
	\sigma_k-12u_x\sum\limits_{k=0}^{\infty} b_{j-k,x}
	\sigma_k-6\sum\limits_{k=0}^{\infty} b_{j-k} \sigma_{k,x}
	-12u_x\sum\limits_{k=0}^{\infty} b_{j+1-k} \sigma_k -  \notag \\
	&& -6u\sum\limits_{k=0}^{\infty} b_{j-k,xx}
	\sigma_k-6u\sum\limits_{k=0}^{\infty} b_{j-k,x}
	\sigma_{k,x}-2u\sum\limits_{k=0}^{\infty} b_{j-k}
	\sigma_{k,xx}-12u\sum\limits_{k=0}^{\infty} b_{j+1-k,x} \sigma_k - \\
	&& -6u\sum\limits_{k=0}^{\infty} b_{j+1-k}
	\sigma_{k,x}-6u\sum\limits_{k=0}^{\infty} b_{j+2-k}
	\sigma_k-\sum\limits_{k=0}^{\infty} \sum\limits_{l=0}^{\infty}
	\sigma_{j-k-l} \sigma_k \sigma_l-  \notag \\
	&& -6u_x\sum\limits_{k=0}^{\infty} \sum\limits_{l=0}^{\infty} b_{j-k-l}
	\sigma_k \sigma_l-6u\sum\limits_{k=0}^{\infty} \sum\limits_{l=0}^{\infty}
	b_{j-k-l,x} \sigma_k \sigma_l-6u\sum\limits_{k=0}^{\infty}
	\sum\limits_{s=0}^{\infty} b_{j-k-l} \sigma_k \sigma_{l,x}-  \notag \\
	&& -6u\sum\limits_{k=0}^{\infty} \sum\limits_{l=0}^{\infty} b_{j+1-k-l}
	\sigma_k \sigma_l-2u\sum\limits_{k=0}^{\infty}
	\sum\limits_{l=0}^{\infty}\sum\limits_{s=0}^{\infty} b_{j-k-l-s} \sigma_k
	\sigma_l \sigma_s=0,  \notag \\
	\notag \\
	&& -\delta_{j,-1}+b_{j,t}+b_{j+3}-\sigma_j-4ub_{j,x}-4ub_{j+1}+  \notag \\
	&& +\sum\limits_{k=0}^{\infty} b_{j-k}
	\partial^{-1}\sigma_{k,t}-4u\sum\limits_{k=0}^{\infty} b_{j-k} \sigma_k=0. 
	\notag
\end{eqnarray}
	Solving the recurrence equations (\ref{eqno09}) sequentially, we obtain 
	\begin{eqnarray}
		&&\sigma _{-1}=\sigma _{0}=0,~~\sigma _{1}=-2u,~~\sigma _{2}=0,~\sigma
		_{3}=-2u_{xx}-2w,~~\sigma _{4}=2u_{xxx}+2w_{x},  \notag  \label{eqno10} \\
		&&\sigma _{5}=2u_{x}^{2}-4uw-2u_{4x}-(8uu_{x})_{x}-2w_{xx},  \notag \\
		&&\sigma _{6}=12uu_{xxx}+8uw_{x}+8wu_{x}+24u_{x}u_{xx}+2u_{5x}+2w_{xxx}, \\
		&&\sigma _{7}=-8{{u}^{2}}w-24{{u}^{2}}u_{xx}-36u{{u}_{x}^{2}}%
		-16uu_{4x}-12uw_{xx}-  \notag \\
		&&-2{{w}^{2}}-12wu_{xx}-40u_{x}\,u_{xxx}-20u_{x}\,w_{x}-26{{u}_{xx}^{2}}%
		-2u_{6x}-2w_{4x},  \notag \\
		&&\sigma _{8}=2w_{5x}{+}16uw_{xxx}{+}36u_{x}\,w_{xx}{+}36u_{xx}\,w_{x}{+}%
		8ww_{x}{+}24{{u}^{2}}w_{x}{+}2u_{7x}{+}20uu_{5x}  \notag \\
		&&{+}60u_{x}\,u_{4x}{+}96u_{xx}\,u_{xxx}{+}16wu_{xxx}{+}48{{u}^{2}u_{xxx}+}%
		192uu_{x}\,u_{xx}{+}48{{u}_{x}^{3}}{+}48uwu_{x}, \notag\\
		&&\sigma_9=-2w_{6x}-20uw_{4x}-56u_xw_{xxx}-76u_{xx}w_{xx}-12ww_{xx}-48u^2w_{xx}
		\notag \\
		&&-10w_x^2-56u_{xxx}w_x-160uu_xw_x-2u_{8x}-24uu_{6x}-84u_xu_{5x}-160u_{xx}u_{4x}
		\notag \\
		&&-20wu_{4x}-80u^2u_{4x}-98u_{xxx}^2-400uu_xu_{xxx}-260uu_{xx}^2-396u_x^2u_{xx}-96uwu_{xx},
		\notag \\
		&&b_{0}=b_{1}=b_{3}=0,~~b_{2}=1,~~b_{4}=2u,~~b_{5}=0,~~b_{6}=4u^{2},~~ 
		\notag \\
		&&b_{7}=0,~~b_{8}=8u^{3},~~b_{9}=0,....  \notag
	\end{eqnarray}%
	Taking into account the representation (\ref{eqno06}) and the expressions (%
	\ref{eqno10}), we obtain that all functionals of the form 
	\begin{equation*}
		\gamma _{2j+1}=\int_{x_{0}}^{x_{0}+2\pi }dx~\sigma
		_{2j+1}[u,w],~~~~~\int_{x_{0}}^{x_{0}+2\pi }dx~\sigma _{2j}[u,w]=0,~~j\in 
		\mathbb{Z}_{+}
	\end{equation*}%
	are conservation laws for the dynamical system (\ref{eqno02}). The first four nonzero functionals are 
	\begin{eqnarray}
		&&\gamma _{1}=-2\int_{0}^{2\pi }udx,~~\gamma _{3}=-2\int_{0}^{2\pi
		}wdx,~~\gamma _{5}=\int_{0}^{2\pi }(2u_{x}^{2}-4uw)dx,~~  \label{eqno11} \\
		&&\gamma _{7}=\int_{0}^{2\pi
		}(-2u_{xx}^{2}-4wu_{xx}+12uu_{x}^{2}-2w^{2}-8u^{2}w)dx.  \notag \\
	\end{eqnarray}%
	Here $\gamma _{2j}=0,~~j\in \mathbb{Z}_{+}$. Using the formula $\mathrm{grad}%
	\gamma _{j}=(\delta \gamma _{j}/\delta u,~\delta \gamma _{j}/\delta w)^{\top
	},~j\in \mathbb{Z}_{+}$, we write out the gradients of the functionals (\ref%
	{eqno11}) 
	\begin{eqnarray}
		&&\mathrm{grad}\gamma _{1}=(-2,~~0)^{\top },~~\mathrm{grad}\gamma
		_{3}=(0,~~-2)^{\top },~~\mathrm{grad}\gamma _{5}=(-4u_{xx}-4w,~~-4u)^{\top }.
		\label{eqno12} \\
		&&\mathrm{grad}\gamma
		_{7}=(-4w_{xx}-4u_{xxxx}-24uu_{xx}-12u_{x}^{2}-16uw,~~-4u_{xx}-4w-{8}%
		u^{2})^{\top },  \notag \\
	\end{eqnarray}
	
	\section{Poisson operators}
	
	We show that the dynamical system (\ref{eqno02}) is bi-Hamiltonian, that is,
	the equalities 
	\begin{equation}  \label{eqno15-0}
		\frac{\partial }{\partial t}(u,w)^{\top }=-\vartheta \mathrm{grad}
		H_{\vartheta }=-\eta \mathrm{grad}H_{\eta },
	\end{equation}
	hold, where the linear skew-symmetric mappings $\vartheta,\eta :T^{\ast
	}(M)\rightarrow T(M)$ with respect to the natural bi-Hamiltonian form $%
	(\cdot |\cdot ):T^{\ast}(M)\times T(M)\rightarrow \mathbb{R}$ are the
	corresponding compatible implectic operators on the functional manifold $M$,
	and $H_{\vartheta },H_{\eta }$ $\in \mathcal{D}(M)$ are the Hamiltonian
	functionals of the system (\ref{eqno02}) on $M$. Moreover, the mapping $%
	\mathrm{grad}:\mathcal{D}(M)\rightarrow T^{\ast }(M)$ is defined for a
	smooth functional $\gamma \in \mathcal{D}(M)$ by means of the limit $\mathrm{%
		lim}_{\varepsilon \rightarrow 0}\gamma \lbrack (u,w)+\varepsilon h]:=\mathrm{%
		grad}\gamma \lbrack u,w]|h)$ for all smooth vectors $h\in T(M)$.
	
	To determine explicitly the corresponding pair of Poisson operators $%
	(\vartheta ,\eta )$, we make use of the Noether invariance equations \cite%
	{PrMyk,HePrytPr,Oev} 
	\begin{eqnarray}  \label{eqno15}
		&& \vartheta ^{\prime }K-\vartheta K^{\prime, \ast }-K^{\prime }\vartheta =0,
		\\
		&& \eta ^{\prime }K-\eta K^{\prime, \ast }-K^{\prime }\eta =0,~~\ ~  \notag
	\end{eqnarray}
	defined on the linear functional manifold $M$ by means of the asymptotic
	small-parameter method developed in \cite{PrMyk,HePrytPr}, where the linear
	operator $K^{\prime, \ast}\colon T^*(M) \to T^*(M)$ in (\ref{eqno15}) is
	given by (\ref{eqno05}).
	
	For convenience, we assume that the vector $(u,~w)^{\top }\in M$ is of first
	order with respect to the small parameter $\mathbb{R}\ni\varepsilon
	\rightarrow 0,$ that is, $u=\varepsilon u^{(1)},~w=\varepsilon w^{(1)}$,
	with respect to a certain natural metric on $M$.
	
	Therefore, representing the operator $\vartheta$ and the vector field $K$ by
	the expansions $\vartheta \sim \vartheta _{0}+\varepsilon \vartheta
	_{1}+\cdots$, $K=\varepsilon K^{(0)}+\varepsilon^{2}K^{(2)}$, where $%
	K^{^{\prime }(j+1)}=K_{j}^{^{\prime }}$, $d/dt\sim d/dt_{0}+\varepsilon
	d/dt_{1}+\cdots$ with respect to the associated evolution parameters $%
	t_{j}\in \mathbb{R}$, $j\in \mathbb{{Z}_{+},}$ and substituting these
	expressions into equations (\ref{eqno15}) for the components of the Poisson
	operator $\vartheta \colon T^{\ast }(M)\rightarrow T(M)$, then equating the
	coefficients of the same powers of the small parameter $\varepsilon%
	\rightarrow 0$, we obtain 
	\begin{eqnarray}
		&& \vartheta_0 K_0^{\prime, \ast}+K_0^{^{\prime }}\vartheta_0=0
		\label{eqno16} \\
		&& \frac{d\vartheta_1}{dt_0}=\vartheta_0 K_1^{\prime, \ast}+\vartheta_1
		K_0^{\prime, \ast}+K_0^{^{\prime }}\vartheta_1+K_1^{^{\prime }} \vartheta_0,
		\label{eqno17} \\
		&& \frac{d\vartheta_2}{dt_0}=-\frac{d\vartheta_1}{dt_1}+ \vartheta_2
		K_0^{\prime, \ast}+\vartheta_1 K_1^{\prime, \ast}+K_1^{^{\prime
		}}\vartheta_1+K_0^{^{\prime }} \vartheta_2, ...  \label{eqno18}
	\end{eqnarray}
	where 
	\begin{eqnarray*}
		&& K_0^{\prime} = \left( 
		\begin{array}{ll}
			\partial^3 & \partial \\ 
			0 & 0 \ 
		\end{array}
		\right),~~K_0^{\prime, \ast} = \left( 
		\begin{array}{ll}
			-\partial^3 & 0 \\ 
			-\partial & 0 \ 
		\end{array}
		\right). \\
		&& K_1^{\prime} =\left( 
		\begin{array}{ll}
			4 \partial u^{(1)} & 0 \\ 
			2u_{xxx}^{(1)}+2u^{(1)}\partial^3+4\partial w^{(1)} & 4\partial u^{(1)} \ 
		\end{array}
		\right), \\
		&& K_1^{\prime, \ast} = \left( 
		\begin{array}{ll}
			-4u^{(1)} \partial & 2u_{xxx}^{(1)}-2 \partial^3 u^{(1)}-4w^{(1)}\partial \\ 
			0 & -4u^{(1)}\partial \ 
		\end{array}
		\right),
	\end{eqnarray*}
	where the equalities $\frac{d}{dt_0} \vartheta_0=\frac{d}{dt_1}
	\vartheta_0=...=\frac{d}{dt_n} \vartheta_0=0$ hold.
	
	Multiplying equations (\ref{eqno16})--(\ref{eqno18}) by the vector $%
	\varphi^{(0)} \in T^{\ast}(M)$, which satisfies the corresponding Lax
	equation (\ref{eqno04}) for $u=w=0$, 
	\begin{eqnarray}
		\frac{d}{dt_0}\varphi^{(0)}+K_0^{\prime, \ast}\varphi^{(0)}=0,
		\label{eqno19}
	\end{eqnarray}
	we obtain 
	\begin{eqnarray}
		&& \frac{d}{dt_0}(\vartheta_0 \varphi^{(0)})=K_0^{^{\prime }}(\vartheta_0
		\varphi^{(0)}),  \label{eqno20} \\
		&& \frac{d}{dt_0}(\vartheta_1 \varphi^{(0)})-K_0^{^{\prime }}(\vartheta_1
		\varphi^{(0)})=\vartheta_0(K_1^{\prime, \ast}\varphi^{(0)})+K_1^{^{\prime
		}}(\vartheta_0 \varphi^{(0)}),  \label{eqno21} \\
		&& \frac{d}{dt_0}(\vartheta_2 \varphi^{(0)})-K_0^{^{\prime }}(\vartheta_2
		\varphi^{(0)})=\vartheta_1(K_1^{\prime, \ast}\varphi^{(0)})+K_1^{^{\prime
		}}(\vartheta_1 \varphi^{(0)})-K^{(2),^{\prime }}(\vartheta_0\varphi^{(0)})),
		\label{eqno22}
	\end{eqnarray}
	where 
	\begin{eqnarray*}
		K^{(2)}=(4u^{(1)}u_x^{(1)},~2u^{(1)}u_{xxx}^{(1)}+4(u^{(1)}w^{(1)})_x)^{\top}.
	\end{eqnarray*}
	
	Taking into account the $2\pi $-periodicity of the manifold $M$, in order to
	solve equations (\ref{eqno20})--(\ref{eqno22}) we employ the Fourier series
	expansion. We represent the elements $(u^{(1)},~w^{(1)})^{\top }\in M$ and $%
	\varphi ^{(0)}=(\varphi _{1}^{(0)},~\varphi _{2}^{(0)})$ in the form 
	\begin{eqnarray}
		&&\varphi _{1}^{(0)}=\sum_{k\in i\mathbb{Z}\setminus\{0\}}\varphi _{1,k}^{(0)}\exp
		(kx+k^{3}t_{0}),~~\varphi _{2}^{(0)}=\sum_{k\in i\mathbb{Z}\setminus\{0\}}\varphi
		_{1,k}^{(0)}k^{-2}\exp (kx+k^{3}t_{0}),  \notag  \label{eqno23} \\
		&&u^{(1)}=\sum_{k\in i\mathbb{Z}\setminus\{0\}}u_{k}^{(1)}\exp
		(kx+k^{3}t_{0})+\sum_{k\in i\mathbb{Z}\setminus\{0\}}w_{k}^{(1)}\exp (kx), \\
		&&w^{(1)}=-\sum_{k\in i\mathbb{Z}\setminus\{0\}}w_{k}^{(1)}k^{2}\exp (kx),  \notag
	\end{eqnarray}%
	For these nonzero Fourier modes, the numbers $u_{k}^{(1)}$, ${w}_{k}^{(1)}$ and $\varphi
	_{1,k}^{(0)}\in \mathbb{C}$ are arbitrary constants. In obtaining the
	solutions (\ref{eqno23}) we made use of equations (\ref{eqno19}) and (\ref%
	{eqno24}), respectively, 
	\begin{equation}  \label{eqno24}
		(u_{t_{0}}^{(1)},~w_{t_{0}}^{(1)})^{\top }=K_{0}^{^{\prime
		}}(u^{(1)},~w^{(1)})^{\top }.
	\end{equation}
	
	Let us denote the entries of the matrix $\vartheta _{0}$ by $\vartheta
	_{0}^{i,j},~i,j=\overline{1,2}$. From the gradient relation \cite%
	{PrMyk,HePrytPr} at order $\varepsilon ^{1}$ 
	\begin{equation*}
		-\vartheta _{0}\mathrm{grad}{H_{\vartheta _{0}}^{(1)}}^{\top }={K^{(1)}}%
		^{\top },
	\end{equation*}%
	where $H_{\vartheta _{0}^{(1)}}=\gamma _{5}^{\left( 1\right) },$ we
	determine these matrix entries explicitly: 
	\begin{eqnarray*}
		-\left( 
		\begin{matrix}
			\vartheta _{0}^{11} & \vartheta _{0}^{12} \\ 
			\vartheta _{0}^{21} & \vartheta _{0}^{22}%
		\end{matrix}%
		\right) \left( 
		\begin{matrix}
			-4u_{xx}^{(1)}-4w^{(1)} \\ 
			-4u^{(1)}%
		\end{matrix}%
		\right) &=&\left( 
		\begin{matrix}
			u_{xxx}^{(1)}+w_{x}^{(1)} \\ 
			0%
		\end{matrix}%
		\right) \\
		\vartheta _{0}^{11}(4u_{xx}^{(1)}+4w^{(1)})-4\vartheta _{0}^{(12)}u^{(1)}
		&=&u_{xxx}^{(1)}+w_{x}^{(1)}, \\
		\vartheta _{0}^{21}(4u_{xx}^{(1)}+4w^{(1)})-4\vartheta _{0}^{(22)}u^{(1)}
		&=&0.
	\end{eqnarray*}
	
	Hence we obtain 
	\begin{equation*}
		\vartheta_0^{11}=\frac 14
		\partial,~~\vartheta_0^{12}=0,~~\vartheta_0^{21}=0,~~\vartheta_0^{22}=0.
	\end{equation*}
	
	Therefore, the operator matrix $\vartheta_0$ has the form 
	\begin{eqnarray}
		\vartheta_0=\frac 14 \left( 
		\begin{matrix}
			\partial & 0 \\ 
			0 & 0 \ 
		\end{matrix}
		\right).  \label{eqno25}
	\end{eqnarray}
	
	Next, we seek the operator $\left( 
	\begin{matrix}
		\vartheta_1^{11} & \vartheta_1^{12} \\ 
		\vartheta_1^{21} & \vartheta_1^{22} \ 
	\end{matrix}
	\right) $ from equation (\ref{eqno21}). Taking into account the explicit
	forms of the operators $\vartheta_0,~K_1^{^{\prime }},~K_1^{\prime, \ast}$
	and introducing the notation 
	\begin{eqnarray}  \label{eqno26}
		&& \vartheta_0(K_1^{\prime, \ast} \varphi^{(0)})+K_1^{^{\prime
		}}(\vartheta_0 \varphi^{(0)})=(g_1,~g_2)^{\top}, \\
		&& \vartheta_1 \varphi^{(0)}=(\psi_1,~\psi_2)^{\top},  \notag
	\end{eqnarray}
	we rewrite system (\ref{eqno21}) in the form 
	\begin{eqnarray}  \label{eqno27}
		&& \frac{d\psi_1}{dt_0}-\psi_{1,xxx}-\psi_{2,x}=g_1, \\
		&& \frac{d\psi_2}{dt_0}=g_2,  \notag
	\end{eqnarray}
	where 
	\begin{eqnarray}  \label{eqno28}
		&& g_1(t_0, x)=\tfrac14\partial(2u_{xxx}^{(1)}-2\partial^3u^{(1)}-4w^{(1)}
		\partial)\varphi_{2}^{(0)}, \\
		&& g_2(t_0, x)=\tfrac14(2u_{xxx}^{(1)}+2u^{(1)}\partial^3+4 \partial w^{(1)})
		\partial \varphi_{1}^{(0)}.  \notag
	\end{eqnarray}
	
	The inhomogeneous equations can be solved by substitution using the linearized relations
	$u^{(1)}_{t_0}=u^{(1)}_{xxx}+w^{(1)}_x$, $w^{(1)}_{t_0}=0$,
	$\varphi^{(0)}_{1,t_0}=\varphi^{(0)}_{1,xxx}$ and
	$\varphi^{(0)}_{2,t_0}=\varphi^{(0)}_{1,x}$.
	A local particular solution is
	\begin{align}
		\psi_1&=\tfrac12\partial(u^{(1)}\varphi_2^{(0)}),\label{eqno30}\\
		\psi_2&=\tfrac12\{u^{(1)}\partial\varphi_1^{(0)}+
		(\partial\circ w^{(1)}+w^{(1)}\circ\partial)\varphi_2^{(0)}\}.\label{eqno29}
	\end{align}
	Direct substitution into (\ref{eqno27}) verifies these expressions without dividing by possibly resonant Fourier frequencies.
	
	This allows us to recover the explicit form of the operator $\vartheta _{1}$%
	, taking into account its skew-symmetric nature: 
	\begin{equation}
		\vartheta _{1}=\frac{1}{2}\left( 
		\begin{array}{ll}
			0 & \partial u^{(1)} \\ 
			u^{(1)}\partial & \partial w^{(1)}+w^{(1)}\partial%
		\end{array}%
		\right) .  \label{eqno31}
	\end{equation}%
	The resulting operator satisfies the Noether invariance equation directly; no higher-order terms are needed.
	The resulting candidate implectic operator has the form
	
	\begin{equation}  \label{eqno32}
		\vartheta =\frac{1}{4}\left( 
		\begin{array}{ll}
			\partial & 2\partial u \\ 
			2u\partial & 2\left( \partial w+w\partial \right)%
		\end{array}%
		\right) .
	\end{equation}
	
	To obtain the second implectic operator $\eta $ (\ref{eqno15-0}), we can use
	the same algorithm with $\gamma_7$ (\ref{eqno11}). But in this specific
	case, to avoid the complicated calculations, we will use the fact, that the
	vector field $(u_x,w_x)^\top$ is also Hamiltonian, $-\eta \mathrm{grad}%
	\gamma_5=(u_x,w_x)^\top$, and always commute with the vector field $K[u,w]$ (%
	\ref{eqno02}). Then, if we represent the functional $\gamma_5$ as $%
	\gamma_5=(\sigma,(u_x,w_x)^\top)$, where $\sigma^{\prime}\neq
	\sigma^{\prime,*}$, then immediately $L_K\sigma=0$ \cite{BlackPrykSam}
	defines on $M$ a second implectic operator (\ref{eqno15-0}) $\eta: T^*(M)\to
	T(M)$ as $\eta^{-1}=\sigma^{\prime}-\sigma^{\prime,*}$. In the formal calculus, or for the following pairing on zero-mean fields, let us represent $\gamma_5$ as 
	\begin{eqnarray}  \label{eqno33}
		&&\gamma_5=\int_0^{2\pi} (2u_x^2-4uw) dx=2(u_x|u_x)-4(u|w)= \\
		&&=2(u_x|u_x)-4(u|\partial^{-1}w_x)=2(u_x|u_x)+4(\partial^{-1}u|w_x)=  \notag
		\\
		&&=(2u_x,4\partial^{-1}u) \left(%
		\begin{array}{c}
			u_x \\ 
			w_x%
		\end{array}%
		\right)=(\sigma,(u_x,w_x)^\top),  \notag
	\end{eqnarray}
	where $\sigma=(2u_x,4\partial^{-1}u)$. Now we can find $\eta^{-1}$ 
	\begin{equation}  \label{eqno34}
		\eta^{-1}=\sigma^{\prime}-\sigma^{\prime,*}= 4\left( 
		\begin{array}{ll}
			\partial & \partial^{-1} \\ 
			\partial^{-1} & 0%
		\end{array}
		\right)
	\end{equation}
	and, consequently, $\eta$: 
	\begin{equation}  \label{eqno35}
		\eta= \frac 14 \left( 
		\begin{array}{ll}
			0 & \partial \\ 
			\partial & -\partial^3%
		\end{array}
		\right)
	\end{equation}
	It is easy to check by straightforward calculations, that $-\eta\mathrm{grad}\gamma_5=(u_x,w_x)^\top$ and the bi-Hamiltonian identity (\ref{eqno15-0}) holds with $H_\vartheta=\gamma_5$ and $H_\eta=\gamma_7$.

	Having the $\vartheta $ and $\eta $, the recursion operator $\Lambda
	:T^{\ast }(M)\rightarrow T^{\ast }(M)$, $\Lambda \mathrm{grad}\gamma _{j}=%
	\mathrm{grad}\gamma _{j+2}$, $j\in \mathbb{{Z}_{+}}$, which satisfy the
	equation 
	\begin{equation} \label{eqno36}
		d\Lambda /dt=[\Lambda ,K^{\prime ,\ast }],
	\end{equation}%
	can be easily found as 
	\begin{equation}
		\Lambda =\eta ^{-1}\vartheta =\left( 
		\begin{array}{ll}
			\partial ^{2}+2\partial ^{-1}u\partial & 2\partial ^{2}u+2\partial
			^{-1}(\partial w+w\partial ) \\ 
			1 & 2u%
		\end{array}%
		\right) .  \label{eqno38}
	\end{equation}

	\begin{remark}
		The recursion operator can also be recovered using the small-parameter method \cite{BlackPrykSam}. Substituting $u=\varepsilon u^{(1)}$, $w=\varepsilon w^{(1)}$ into (\ref{eqno38}) gives $\Lambda=\Lambda_0+\varepsilon\Lambda_1$, where
		\begin{equation}\label{eqno41}
			\Lambda_0=\begin{pmatrix}\partial^2&0\\1&0\end{pmatrix},\qquad
			\Lambda_1=\begin{pmatrix}2\partial^{-1}u^{(1)}\partial&2\partial^2u^{(1)}+2\partial^{-1}(\partial w^{(1)}+w^{(1)}\partial)\\0&2u^{(1)}\end{pmatrix}.
		\end{equation}
		The coefficients of order $\varepsilon^2$ and higher vanish for this operator.
	\end{remark}
	
	\section{Lax pair}
	
	In this section we construct a Lax representation for the nonlinear
	dynamical system (\ref{eqno02}) by means of the gradient-holonomic algorithm
	developed in \cite{PrMyk,BlackPrykSam,Drobotska1993}, making use of the compatible implectic operators
	$\vartheta$ and $\eta$ given by (\ref{eqno32}) and (\ref{eqno35}), respectively.
	To this end, we seek the Lax operator in the matrix differential form
	\begin{equation}
		L=\boldsymbol{1}\frac{\partial }{\partial x}-A[u,w;\lambda ],\ \ \ {tr}%
		A[u,w,;\lambda ]=0  \label{eqno42}
	\end{equation}
	where $\boldsymbol{1}$ is the identity matrix and $A[u,w;\lambda]$ is a
	local matrix-valued smooth functional on $M$, depending on the spectral
	parameter $\lambda\in\mathbb{C}\setminus\{0\}$. Denote by $S(x;\lambda)$ the
	monodromy matrix associated with the operator (\ref{eqno42}) and introduce
	the functional	
	\begin{equation}
		\bigtriangleup (x_{0};\lambda )={tr}S(x_{0};\lambda ),  \label{eqno43}
	\end{equation}	
	where $x_0$ is an arbitrary fixed point. Assuming that the matrix $A$
	depends on the phase variables $u,w$ but not on their derivatives, the
	variational gradient of this functional is given by
	\begin{equation}
		\varphi (\lambda )={grad}\bigtriangleup (x_{0};\lambda )={tr}
		(S(x;\lambda )(A_{u},A_{w})^{T}),  \label{eqno44}
	\end{equation}	
	where $A_u$ and $A_w$ denote the partial derivatives of $A$ with respect to
	$u$ and $w$. In accordance with the gradient-holonomic algorithm, we seek
	$A$ such that the gradient (\ref{eqno44}) satisfies the spectral relation
	for the recursion operator (\ref{eqno38}), namely,	
	\begin{equation}  \label{eqno45}
		\lambda \eta \varphi(\lambda)=\vartheta \varphi(\lambda)
	\end{equation}	
	The monodromy matrix $S(x;\lambda)$ satisfies the Novikov--Marchenko
	equation	
	\begin{equation}
		\frac{\partial }{\partial x}S=[A,S]  \label{eqno46}
	\end{equation}	
	Using (\ref{eqno46}) and the cyclic invariance of the trace, for any
	matrix-valued local functional $X$ we obtain
	\[
	\frac{d}{dx}\operatorname{tr}(SX)=
	\operatorname{tr}\left(S\left(\frac{dX}{dx}+[X,A]\right)\right).
	\]
	Applying this identity successively to (\ref{eqno44}), substituting the
	explicit expressions for the implectic operators into (\ref{eqno45}),
	and imposing the corresponding matrix identities, we arrive at the
	following system of equations for $A(u,w;\lambda)$:	
	\begin{equation}
		\left\{ 
		\begin{array}{l}
			\lambda\left( \frac{d}{dx}{A_{w}}{+}\left[ {A_{w}}{,}A\right] \right) {=%
			}2u_{x}{A_{w}+}2u\left( \frac{d}{dx}{A_{w}}{+}\left[ {A_{w}}{,}A\right]
			\right) {+}\left( \frac{d}{dx}{A_{u}}{+}\left[ {A_{u}}{,}A\right] \right) ,
			\\ 
			\\ 
			{{\lambda }}(\frac{d}{dx}{A_{u}}{+}\left[ {A_{u}}{,}A\right] {-(}\frac{d%
			}{dx}\left( \frac{d}{dx}\left( \frac{d}{dx}{A_{w}}{+}\left[ {A_{w}}{,}A%
			\right] \right) {+}\left[ \frac{d}{dx}{A_{w}}{+}\left[ {A_{w}}{,}A\right] {,}%
			A\right] \right) \\ 
			{+}\left[ \frac{d}{dx}\left( \frac{d}{dx}{A_{w}}{+}\left[ {A_{w}}{,}A\right]
			\right) {+}\left[ \frac{d}{dx}{A_{w}}{+}\left[ {A_{w}}{,}A\right] {,}A\right]
			{,}A\right] )) \\ 
			{=}2\left( w_{x}{A_{w}+}2w\left( \frac{d}{dx}{A_{w}}{+}\left[ {A_{w}}{,}A%
			\right] \right) \right) {+}2u\left( \frac{d}{dx}{A_{u}}{+}\left[ {A_{u}}{,}A%
			\right] \right)%
		\end{array}%
		\right.  \label{eqno47}
	\end{equation}	
	Since the matrix equations (\ref{eqno47}) are to hold for arbitrary phase
	variables $(u,w)\in M$, the coefficients of the highest derivatives
	$u_{xxx}$ and $w_{xxx}$ in the second equation must vanish independently.
	It follows that $A_{wu}=A_{ww}=0$ and hence $dA_w/dx=0$.
	Taking this condition into account, we rewrite (\ref{eqno47}) in the form	
	\begin{equation}
		\left\{ 
		\begin{array}{l}
			\lambda\left[ {A_{w}}{,}A\right] {=}2u_{x}{A_{w}+}2u\left[ {A_{w}}{,}A %
			\right] +\frac{d}{dx}{A_{u}+}\left[ {A_{u}}{,}A\right] , \\ 
			\\ 
			{{\lambda }}\left( {-}\left[ \frac{{d}}{{d}x}\left[ {A_{w}}{,}A\right] {%
				+ }\left[ \left[ {A_{w}}{,}A\right] {,}A\right] {,}A\right] {-}\left( \frac{{%
					d} }{{d}x}\left[ \left[ {A_{w}}{,}A\right] {,}A\right] \right) {-}\frac{{{d}%
					^{2} }}{{d}{{x}^{2}}}\left[ {A_{w}}{,}A\right] {+}\left( \frac{{d}}{{d}x}{%
				A_{u}} \right) {+}\left[ {A_{u}}{,}A\right] \right) {=} \\ 
			2{A_{w}}\left( \frac{{d}}{{d}x}w\right) {+}4\left[ {A_{w}}{,}A\right] w{+}
			2\left( \frac{{d}}{{d}x}{A_{u}}\right) u{+}2\left[ {A_{u}}{,}A\right] u%
		\end{array}
		\right.  \label{eqno48}
	\end{equation}
	
	Expanding the commutators in (\ref{eqno48}) and collecting the terms
	containing matrix products and their derivatives, we obtain the equivalent
	system
	\begin{equation}
		\left\{ 
		\begin{array}{l}
			\left( {A_{w}} A\right) {{\lambda }}{-}\left( A {A_{w}}\right) {{\
					\lambda }}{=}2{A_{w}}\left( \frac{{d}}{{d}x}u\right) {+}2\left( {A_{w}}{%
				. }A\right) u{-}2\left( A {A_{w}}\right) u{+}\frac{{d}}{{d}x}{A_{u}}{+}{%
				A_{u} } A{-}A {A_{u}} \\ 
			\\ 
			{-}\left( {A_{w}} \frac{{{d}^{2}}}{{d}{{x}^{2}}}A\right) {{\lambda }-}
			2\left( {A_{w}} \frac{{d}}{{d}x}A A\right) {{\lambda }}{-}\left( {\
				A_{w}} {{A}^{3}}\right) {{\lambda }}{-}\left( {A_{w}} A \frac{{d}}{
				{d}x}A\right) {{\lambda }} \\ 
			{+}\left( \frac{{d}}{{d}x}{A_{u}}\right) {{\lambda }}{+}\left( {A_{u}} 
			A\right) {{\lambda }}{+}\left( \frac{{{d}^{2}}}{{d}{{x}^{2}}}A {A_{w}}
			\right) {{\lambda }+}3\left( \frac{{d}}{{d}x}A {A_{w}} A\right) {{\
					\lambda }} \\ 
			{-}\left( \frac{{d}}{{d}x}A A {A_{w}}\right) {{\lambda }}{+}\left( {{%
					\ A}^{3}} {A_{w}}\right) {{\lambda }-}3\left( {{A}^{2}} {A_{w}} 
			A\right) {{\lambda }}{+}3\left( A {A_{w}} \frac{{d}}{{d}x}A\right) {{%
					\ \lambda }} \\ 
			{+}3\left( A {A_{w}} {{A}^{2}}\right) {{\lambda }-}\left( A {A_{u}}
			\right) {{\lambda }}{-}2\left( A \frac{{d}}{{d}x}A {A_{w}}\right) {{%
					\ \lambda }=} \\ 
			{=}2{A_{w}}\left( \frac{{d}}{{d}x}w\right) {+}4\left( {A_{w}} A\right) w{-}
			4\left( A {A_{w}}\right) w{+}2\left( \frac{{d}}{{d}x}{A_{u}}\right) u{+}
			2\left( {A_{u}} A\right) u{-}2\left( A {A_{u}}\right) u%
		\end{array}
		\right.  \label{eqno49}
	\end{equation} 
	The equality $dA_w/dx=0$ implies that $A_w$ depends on the spectral
	parameter $\lambda$ only. Comparing the coefficients of $u_x$ and $w_x$
	in the first equation of (\ref{eqno47}), we find
	\[
	2u_xA_w=-\frac{dA_u}{dx},\qquad A_u=-2uA_w+C_1,
	\]
	where $C_1$ is a matrix independent of the phase variables. The remaining
	terms of the first equation yield
	\[
	(\lambda-2u)[A_w,A]=[A_u,A].
	\]
	In particular, this relation is satisfied by choosing $C_1=\lambda A_w$,
	which gives
	\[
	A_u=(\lambda-2u)A_w.
	\]
	We now seek a nontrivial solution in the Lie algebra $\mathfrak{sl}(2;\mathbb C)$.
	Let $H,E,F$ denote its standard basis matrices,
	\[
	H=\begin{pmatrix}1&0\\0&-1\end{pmatrix},\qquad
	E=\begin{pmatrix}0&1\\0&0\end{pmatrix},\qquad
	F=\begin{pmatrix}0&0\\1&0\end{pmatrix}.
	\]
	Accordingly, we represent the matrices $A$ and $A_w$ as
	\begin{eqnarray*}
		&&A = aH+bE+cF,\\
		&&A_w = a_1H+b_1E+c_1F,
	\end{eqnarray*}
	where $a,b,c$ are functions of the phase variables $u,w$ and the spectral
	parameter $\lambda$, whereas $a_1,b_1,c_1$ depend only on $\lambda$.
	Substituting these representations into the second equation of
	(\ref{eqno49}), and using the commutation relations
	$[H,E]=2E$, $[H,F]=-2F$ and $[E,F]=H$, we obtain, for the nontrivial branch
	$[A_w,A]\ne0$, the relation
	\[
	a^2+bc=\frac{\lambda}{4}-u+\frac{u^2-w}{\lambda}.
	\]
	Indeed, comparison of the terms not containing derivatives of the phase
	variables gives
	$\lambda[[[A_w,A],A],A]=((\lambda-2u)^2-4w)[A_w,A]$.
	Since $A^2=(a^2+bc)\boldsymbol{1}$, the triple commutator on the left is
	$4(a^2+bc)[A_w,A]$.
	A particular solution of the resulting system can be chosen in the form
	\[
	a=0,\qquad b=1,\qquad c=\frac{\lambda}{4}-u+\frac{u^2-w}{\lambda}.
	\]
	Consequently, the matrix $A[u,w;\lambda]$ defining the spatial Lax
	representation (\ref{eqno42}) takes the explicit form
	\[
	A[u,w;\lambda]=\begin{pmatrix}
		0&1\\[2pt]
		\displaystyle\frac{\lambda}{4}-u+\frac{u^2-w}{\lambda}&0
	\end{pmatrix}.
	\]
	An alternative derivation of the Lax pair, including its temporal part
	and the verification of the compatibility condition, is presented in the
	following remark.
	
	\begin{remark}
		We consider the system \eqref{eqno02}.
%		\begin{equation}  \label{eq:mnw-system}
%			u_t=u_{xxx}+4uu_x+w_x,\qquad w_t=2uu_{xxx}+4(uw)_x.
%		\end{equation}
		Let $D=\partial_x$ and use the compatible Poisson operators 
		\begin{equation}  \label{eq:mnw-poisson}
			\vartheta=\frac14%
			\begin{pmatrix}
				D & 2D\circ u \\ 
				2u\circ D & 2(D\circ w+w\circ D)%
			\end{pmatrix}%
			,\qquad \eta=\frac14%
			\begin{pmatrix}
				0 & D \\ 
				D & -D^3%
			\end{pmatrix}%
			.
		\end{equation}
		Here $u$ and $w$ denote multiplication operators, and $\circ$ denotes
		operator composition. The spectral-gradient relation is 
		\begin{equation}  \label{eq:mnw-spectral-pencil}
			\vartheta\varphi=\lambda\eta\varphi,\qquad
			\varphi=(\varphi_u,\varphi_w)^\top,\qquad \lambda\ne0.
		\end{equation}
		The first component of \eqref{eq:mnw-spectral-pencil} gives 
		\begin{equation}
			D\{\varphi_u+(2u-\lambda)\varphi_w\}=0.
		\end{equation}
		For the nonconstant spectral branch we choose the integration constant zero,
		so that $\varphi_u=(\lambda-2u)\varphi_w$. Substitution into the second
		component, with $f=\varphi_w$, yields 
		\begin{equation}  \label{eq:mnw-thirdorder}
			\lambda f_{xxx}+ \big[4w-(\lambda-2u)^2\big]f_x+ 2\big[(\lambda-2u)u_x+w_x%
			\big]f=0.
		\end{equation}
		Set 
		\begin{equation}  \label{eq:mnw-potential}
			V(u,w;\lambda)=\frac{(\lambda-2u)^2-4w}{4\lambda} =\frac\lambda4-u+\frac{%
				u^2-w}{\lambda}.
		\end{equation}
		Then \eqref{eq:mnw-thirdorder} becomes 
		\begin{equation}  \label{eq:mnw-squared}
			f_{xxx}-4Vf_x-2V_xf=0.
		\end{equation}
		Equation \eqref{eq:mnw-squared} is the squared-eigenfunction equation for 
		\begin{equation}  \label{eq:mnw-scalarx}
			\psi_{xx}=V\psi.
		\end{equation}
		Indeed, if $\psi_1$ and $\psi_2$ are any two solutions of %
		\eqref{eq:mnw-scalarx}, then $f=\psi_1\psi_2$ solves \eqref{eq:mnw-squared}.
		
		To construct the time evolution, let 
		\begin{equation}  \label{eq:mnw-scalart}
			\psi_t=a\psi_x-\frac12a_x\psi, \qquad a(u;\lambda)=\lambda+2u.
		\end{equation}
		The compatibility of \eqref{eq:mnw-scalarx} and \eqref{eq:mnw-scalart} is
		equivalent to 
		\begin{equation}  \label{eq:mnw-vflow}
			V_t=aV_x+2a_xV-\frac12a_{xxx}.
		\end{equation}
		For the functions in \eqref{eq:mnw-potential} and \eqref{eq:mnw-scalart},
		the two sides of \eqref{eq:mnw-vflow} are 
		\begin{align}
			V_t&=-u_t+\frac{2uu_t-w_t}{\lambda}, \\
			aV_x+2a_xV-\tfrac12a_{xxx} &=-u_{xxx}-4uu_x-w_x +\frac{8u^2u_x-2uw_x-4wu_x}{%
				\lambda}.
		\end{align}
		Equating the coefficients of $\lambda^0$ and $\lambda^{-1}$ gives first $%
		u_t=u_{xxx}+4uu_x+w_x$ and then $w_t=2uu_{xxx}+4(uw)_x$, which is precisely %
		\eqref{eqno02}.
		
		Equivalently, setting $\Psi =(\psi ,\psi _{x})^{\top }$, the scalar pair %
		\eqref{eq:mnw-scalarx}--\eqref{eq:mnw-scalart} becomes 
		\begin{equation}
			{\quad \Psi_x=A\Psi,\qquad\Psi_t=B\Psi,\qquad A=%
				\begin{pmatrix}
					0 & 1 \\ 
					V & 0%
				\end{pmatrix}%
				,\quad B=%
				\begin{pmatrix}
					-u_x & \lambda+2u \\ 
					(\lambda+2u)V-u_{xx} & u_x%
				\end{pmatrix}%
				\quad}  \label{eq:mnw-matrixpair}
		\end{equation}%
		where the both matrices $A,B$ are traceless. The zero-curvature equation 
		\begin{equation}
			A_{t}-B_{x}+[A,B]=0  \label{eq:mnw-zc}
		\end{equation}%
		has three identically zero entries. Its remaining entry is 
		\begin{align}
			\left( A_{t}-B_{x}+[A,B]\right) _{21}& =\left( 1-\frac{2u}{\lambda }\right)
			(u_{xxx}+4uu_{x}+w_{x}-u_{t})  \notag  \label{eq:mnw-z21} \\
			& \quad +\frac{1}{\lambda }\left( 2uu_{xxx}+4(uw)_{x}-w_{t}\right) .
		\end{align}%
		Consequently, \eqref{eq:mnw-zc} holds for all $\lambda \neq 0$ if and only
		if \eqref{eqno02} is satisfied. Thus $L=D-A$ is a matrix Lax operator
		for the system \eqref{eqno02}.
	\end{remark}
	
	The main result can be formulated as a following theorem.
\begin{theorem}\label{thm:mnw-integrability}
	The Mikhailov--Novikov--Wang nonlinear dynamical system
	\eqref{eqno02}, defined on the periodic functional manifold
	$M\subset C^{\infty}(\mathbb{R}/2\pi\mathbb{Z};\mathbb{R}^{2})$,
	possesses the following integrability properties:
	
	\begin{enumerate}
		
		\item The dynamical system admits a bi-Hamiltonian
		representation
		\begin{equation}
			\frac{d}{dt}(u,w)^{\top}
			= K[u,w]
			= -\vartheta\operatorname{grad}\gamma_{5}
			= -\eta\operatorname{grad}\gamma_{7},
		\end{equation}
		where $\vartheta,\eta:T^{*}(M)\rightarrow T(M)$
		are the compatible implectic operators given by
		\eqref{eqno32} and \eqref{eqno35}, respectively,
		and the Hamiltonian functionals $\gamma_{5},\gamma_{7}$
		are given by \eqref{eqno11}.
		
		\item The corresponding formal recursion operator
		\begin{equation}
			\Lambda=\eta^{-1}\vartheta:
			T^{*}(M)\rightarrow T^{*}(M),
		\end{equation}
		given explicitly by \eqref{eqno38}, satisfies the
		operator Lax equation
		\begin{equation}
			\frac{d\Lambda}{dt}
			=[\Lambda,K^{\prime,*}].
		\end{equation}
		
		\item The dynamical system admits the matrix Lax
		representation
		\begin{equation}
			\frac{\partial\Psi}{\partial x}=A\Psi,
			\qquad
			\frac{\partial\Psi}{\partial t}=B\Psi,
		\end{equation}
		where the matrices
		$A,B\in\mathfrak{sl}(2;\mathbb{C})$ are given by
		\begin{equation}
			A[u,w;\lambda]=
			\begin{pmatrix}
				0 & 1\\
				V & 0
			\end{pmatrix},
			\qquad
			B[u,w;\lambda]=
			\begin{pmatrix}
				-u_x & \lambda+2u\\
				(\lambda+2u)V-u_{xx} & u_x
			\end{pmatrix},
		\end{equation}
		with
		\begin{equation}
			V=\frac{\lambda}{4}-u+\frac{u^{2}-w}{\lambda},
			\qquad
			\lambda\in\mathbb{C}\setminus\{0\}.
		\end{equation}
		The compatibility condition
		\begin{equation}
			A_t-B_x+[A,B]=0
		\end{equation}
		for all $\lambda\neq 0$ is equivalent to the nonlinear
		dynamical system \eqref{eqno02}.
		
		\item The spectral invariants of the monodromy matrix
		$S(x;\lambda)$ associated with the spatial Lax operator
		\begin{equation}
			L=\boldsymbol{1}\partial-A[u,w;\lambda]
		\end{equation}
		are conservation laws of the dynamical system.
		In particular, the generating functional
		\begin{equation}
			\Delta(\lambda)=\operatorname{tr}S(x;\lambda)
		\end{equation}
		satisfies the spectral-gradient relation
		\begin{equation}
			(\vartheta-\lambda\eta)
			\operatorname{grad}\Delta(\lambda)=0.
		\end{equation}
		
		\item The formal asymptotic expansion of the scalar
		spectral problem associated with the matrix $A$
		generates an infinite hierarchy of local conserved
		functionals.
		
	\end{enumerate}
	
	Moreover, under the invertible point transformation
	\begin{equation}
		(u,w)\mapsto(u,z),\qquad z=w-u^{2},
	\end{equation}
	the dynamical system \eqref{eqno02} is transformed
	into the Ito dynamical system \eqref{eq:ito-system},
	and the corresponding spatial Lax representation
	reduces, upon the reparametrization $\lambda=k^{2}$,
	to the known spectral representation of the Ito
	system.
	
	Consequently, the Mikhailov--Novikov--Wang dynamical
	system \eqref{eqno02} is a bi-Hamiltonian and
	Lax-integrable nonlinear dynamical system on the
	functional manifold $M$.
	
\end{theorem}
	
\noindent\textit{Proof.}
The bi-Hamiltonian representation follows from the
explicit expressions for the conservation laws
\eqref{eqno11} and the compatible implectic operators
\eqref{eqno32} and \eqref{eqno35} constructed in Section~3.
The corresponding formal recursion operator
$\Lambda=\eta^{-1}\vartheta$ satisfies
\eqref{eqno36} as a consequence of the Noether
invariance equations for the operators $\vartheta$
and $\eta$.

The spatial Lax matrix $A[u,w;\lambda]$ has been
constructed by means of the gradient-holonomic
algorithm using the spectral-gradient relation
\eqref{eqno45} and the Novikov--Marchenko equation
\eqref{eqno46}. The temporal Lax matrix
$B[u,w;\lambda]$ and the equivalence of the
zero-curvature condition to the dynamical system
\eqref{eqno02} follow from the calculations presented
in Remark~2.

Furthermore, owing to the periodicity of the
matrices $A$ and $B$ with respect to the spatial
variable $x$, the monodromy matrix satisfies
the evolution equation
\begin{equation}
	\frac{dS}{dt}=[B,S].
\end{equation}
Consequently,
\begin{equation}
	\frac{d}{dt}\operatorname{tr}S^{n}(x;\lambda)=0,
	\qquad n\in\mathbb{N},
\end{equation}
which establishes the conservation of its spectral
invariants. The formal Riccati expansion associated
with the scalar spectral problem
\eqref{eq:mnw-scalarx} yields an infinite hierarchy
of local conserved functionals.

Finally, the equivalence of the dynamical system
\eqref{eqno02} to the Ito system follows directly
from the point transformation \eqref{eq:ito-transform}.
Under this transformation, the spectral potential
takes the form
\begin{equation}
	V=\frac{\lambda}{4}-u-\frac{z}{\lambda},
\end{equation}
which, upon setting $\lambda=k^{2}$, coincides with
the spectral potential of the Ito dynamical system
\cite{BlackPrykSam}.

The theorem is proved.
\hfill$\square$
	
	\paragraph{Spectral conservation laws.}
	For a formal scalar eigenfunction in the last remark, set $r=\psi_x/\psi$ and write $\lambda=k^2$. The Riccati equation $r_x+r^2=V$ admits the expansion $r=k/2+\sum_{n\geq1}r_n k^{-n}$. Its coefficients are determined algebraically by
	\[
	r_1=-u,\qquad r_{n+1}=\delta_{n,2}(u^2-w)-D r_n-\sum_{i+j=n,\ i,j\geq1}r_i r_j\quad(n\geq1).
	\]
	The temporal equation gives $r_t=D[(k^2+2u)r-u_x]$. Thus every $\int_0^{2\pi}r_n\,dx$ is formally conserved. In particular, the first four odd integrals, multiplied by two, give the densities in (\ref{eqno11}) modulo total derivatives. The asymptotic parameter in Section 2 corresponds to $k$ here, rather than the pencil parameter $k^2$. Under (\ref{eq:ito-transform}), the spatial potential is $V=\lambda/4-u-z/\lambda$. Upon setting $\lambda=k^2$, the resulting spatial matrix coincides with the Ito matrix in \cite{BlackPrykSam}. Thus the spectral matrix is a reconstruction in MNW variables, not a previously unknown spectral problem. The first Hamiltonian operator similarly transforms into one quarter of the first Ito operator in \cite{BlackPrykSam}. For periodic $A,B$, the monodromy satisfies $S_t=[B,S]$, which also proves conservation of its trace.
	
\section{Conclusion}

In the present work, the integrability properties of the
Mikhailov--Novikov--Wang nonlinear dynamical system
\eqref{eqno02} have been investigated within the framework
of the gradient-holonomic approach. The asymptotic analysis
of the adjoint linearized equation has enabled us to construct
a hierarchy of local conservation laws, whereas the
small-parameter method applied to the Noether invariance
equations has led to the explicit construction of two
compatible implectic operators and the corresponding formal
recursion operator.

Making use of the spectral relation associated with the
implectic pair and the Novikov--Marchenko equation for the
monodromy matrix, we have constructed a matrix Lax
representation directly in the framework of the Lie algebra
$\mathfrak{sl}(2;\mathbb{C})$. An alternative construction
based on the scalar spectral problem has provided an
independent verification of the resulting Lax representation.
These results demonstrate the effectiveness of the
gradient-holonomic algorithm in the simultaneous construction
of Hamiltonian and spectral structures of nonlinear
dynamical systems.

Of particular interest is the relationship established between
the Mikhailov--Novikov--Wang dynamical system and the Ito
system by means of the invertible point transformation
$z=w-u^2$. This relationship provides a natural explanation
for the coincidence of their spatial spectral problems
under an appropriate reparametrization of the spectral
parameter. The principal contribution of the present work
therefore consists in the direct and unified reconstruction
of the integrability structures in the original $(u,w)$
variables, independently of their previously known
counterparts in the Ito hierarchy.

Further investigations will be devoted to a systematic
comparison of the corresponding multi-Hamiltonian
structures and recursion operators, the construction of
higher commuting flows, and the analysis of the functional
independence and involutivity of the associated conservation
laws on appropriate symplectic leaves.

\section{Acknowledgements}

The authors thank the participants of the seminar at the Department of
Applied Mathematics, University of Agriculture in Kraków, for their
remarks and suggestions. Special thanks go to our colleagues M. Ptak
and A. K. Prykarpatski for their continued interest, fruitful discussions,
and help in preparing the manuscript.

\section*{Declarations}

\begin{itemize}
	\item \textbf{Funding:} This research was financed from the subsidy of the Ministry of Science and Higher Education for the Hugo Kołłątaj Agricultural University in Kraków for the year 2026.
	\item \textbf{Conflict of interest/Competing interests:} The authors declare that they have no known competing financial interests or personal relationships that could have appeared to influence the work reported in this paper.
	\item \textbf{Ethics approval and consent to participate:} Not applicable.
	\item \textbf{Consent for publication:} Not applicable.
	\item \textbf{Data availability:} Not applicable.
	\item \textbf{Materials availability:} Not applicable.
	\item \textbf{Code availability:} Not applicable.
	\item \textbf{Declaration of Generative AI and AI-assisted technologies in the manuscript preparation process:} During the preparation of this manuscript, the author used ChatGPT (OpenAI) to improve language, grammar, and readability. After using this tool, the author reviewed and edited the content as needed and takes full responsibility for the content of the published article.
	\item \textbf{Author contribution:} The authors contributed equally to this work.
\end{itemize}


\begin{thebibliography}{99}
		
		
		
		
		
		
		
		
		\bibitem{PrMyk} \textit{Prykarpatsky A.K., Mykytiuk I.Y.} Algebraic
		integrability of nonlinear dynamical systems on manifolds: classical and
		quantum aspects // Kluwer Acad. Publ, Dordrecht, 1998, Mathematics and Its Applications, vol. 443.
		\url{https://doi.org/10.1007/978-94-011-4994-5}.
		
		
		\bibitem{HePrytPr} \textit{Hentosh O.E., Prytula M.M., Prykarpatsky A.K.}
		Differential-Geometric and
		Lie-Algebraic Foundations for the Study of Integrable Nonlinear Dynamical
		Systems on Functional Manifolds // Lviv: Lviv University Publishing House --
		2006 (in Ukrainian).
		
		
		\bibitem{Oev} \textit{Oevel W.} Poisson brackets for integrable lattice
		systems // Algebraic aspect of integrable systems. -- Boston, 1996, pp. 261--283.
		\url{https://doi.org/10.1007/978-1-4612-2434-1_13}.
		
		
		\bibitem{Mikhailov2007} A.V. Mikhailov, V.S. Novikov, and J.P. Wang, \textit{%
			On classification of integrable nonevolutionary equations}, Studies in
		Applied Mathematics, 118(4) (2007), pp. 419--457.
		\url{https://doi.org/10.1111/j.1467-9590.2007.00376.x}.
		
		
		\bibitem{Ray2021} S. Saha Ray and S. Singh, \textit{New various multisoliton
			kink-type solutions of the (1+1)-dimensional Mikhailov--Novikov--Wang
			equation}, Mathematical Methods in the Applied Sciences, 44(18) (2021), pp.
		14690--14702.
		\url{https://doi.org/10.1002/mma.7736}.
		
		
		\bibitem{Akbulut2023} A. Akbulut, M. Kaplan, and M.K. Kaabar, \textit{New
			exact solutions of the Mikhailov-Novikov-Wang equation via three novel
			techniques}, Journal of Ocean Engineering and Science, 8(1) (2023), pp.
		103--110.
		\url{https://doi.org/10.1016/j.joes.2021.12.004}.
		
		
		\bibitem{Kumar2023} A. Kumar and S. Kumar, \textit{Dynamic nature of
			analytical soliton solutions of the (1+1)-dimensional Mikhailov-Novikov-Wang
			equation using the unified approach}, International Journal of Mathematics
		and Computer in Engineering, 1(2) (2023), pp. 217--228.
		\url{https://doi.org/10.2478/ijmce-2023-0018}.
		
		
		\bibitem{Khater2024} M.M.A. Khater, \textit{Exploring accurate soliton
			propagation in physical systems: a computational study of the
			(1+1)-dimensional MNW integrable equation}, Computational and Applied
		Mathematics, 43(3) (2024), 120.
		\url{https://doi.org/10.1007/s40314-024-02639-0}.
		
		
		\bibitem{Han2023} T. Han and M.M.A. Khater, \textit{Numerical and
			computational investigation of soliton propagation in physical systems via
			computational schemes: (1+1)-dimensional MNW integrable equation}, Results
		in Physics, 50 (2023), 106567.
		\url{https://doi.org/10.1016/j.rinp.2023.106567}.
		
		
		\bibitem{Wazwaz2022} A.M. Wazwaz, W. Albalawi, and S.A. El-Tantawy, \textit{%
			New integrable (3+1)-dimensional Mikhailov-Novikov-Wang equation: multiple
			soliton solutions and other physical solutions}, Romanian Reports in
		Physics, 74(3) (2022), 114.
		
		\bibitem{Shan2012} X. Shan and J. Zhu, \textit{The Mikhauilov--Novikov--Wang
			hierarchy and its Hamiltonian structures}, Acta Physica Polonica B, 43(10)
		(2012), pp. 1953--1963.
		\url{https://doi.org/10.5506/APhysPolB.43.1953}.
		
		
		\bibitem{Demiray2023} S. Tuluce Demiray and U. Bayrakci, \textit{A study on
			the solutions of (1+1)-dimensional Mikhailov-Novikov-Wang equation},
		Mathematical Modelling and Numerical Simulation with Applications, 3(2)
		(2023), pp. 101--110.
		\url{https://doi.org/10.53391/mmnsa.1317989}.
		
		
		\bibitem{Hossain2024} M.N. Hossain, M.M. Miah, M.S. Abbas, K. El-Rashidy,
		J.R.M. Borhan, and M. Kanan, \textit{An analytical study of the
			Mikhailov--Novikov--Wang equation with stability and modulation instability
			analysis in industrial engineering via multiple methods}, Symmetry, 16(7)
		(2024), 879.
		\url{https://doi.org/10.3390/sym16070879}.
		
		
		\bibitem{Younas2025} T. Younas and J. Ahmad, \textit{Precise solitary wave
			solutions via advanced computational techniques in the (1+1)-dimensional MNW
			integrable equation}, High Energy Density Physics, 57 (2025), 101236.
		\url{https://doi.org/10.1016/j.hedp.2025.101236}.
		
		
		\bibitem{BlackPrykSam} Blackmore, Denis ; Prykarpatsky, Anatoliy K. ;
		Samoylenko, Valeriy Hr., Nonlinear dynamical systems of mathematical
		physics : Spectral and symplectic integrability analysis. World Scientific
		Publishing Co., 2011. 543 p.
		\url{https://doi.org/10.1142/7960}.
		
		\bibitem{Drobotska1993} I. S. Drobotska, \textit{Analysis of complete integrability of a system inverse to the nonlinear Benney-Kaup system}. Ukr Math J 45, 373–382 (1993). \url{https://doi.org/10.1007/BF01061009}
		
	\end{thebibliography}
\end{document}